\documentclass[manuscript,screen,nonacm]{acmart}
\authorsaddresses{}

\AtBeginDocument{%
  }

\begin{document}

\title{The Deepfake Hydra: An empirical audit of open-weights deepfake models post-takedown}

\author{Will Hawkins}
\affiliation{%
  \institution{University of Oxford}
  \city{Oxford}
  \country{United Kingdom}
}

\author{Chris Russell}
\affiliation{%
  \institution{University of Oxford}
  \city{Oxford}
  \country{United Kingdom}}

\author{Brent Mittelstadt}
\affiliation{%
  \institution{University of Oxford}
  \city{Oxford}
  \country{United Kingdom}}

\begin{abstract}
In May 2025 tens of thousands of downloadable model weights designed to generate images of specific identifiable people, mostly women, were removed by the Civitai platform. Over a year later we audit the impact of this takedown. We follow 34,439 deepfake models previously hosted on the site, finding that 99.3\% were removed by Civitai. Using CivArchive, an index that tracks model files via SHA-256 hashes, we determine whether models continue to persist on other platforms. We show that 98.9\% of deepfake models remain indexed online. A hash-identical mirrored file can be found for 83.5\% of models, mostly found on two platforms: TensorFiles and Hugging Face. 50,767 mirrors in total are identified, with some models mirrored over 100 times. Although Hugging Face has taken sporadic enforcement action against deepfake models, more continue to be uploaded. This creates a "hydra effect" where deleted models persist through a web of mirrors. These results show that removal of weights from one platform does not ensure that they disappear from the ecosystem. We propose deploying and maintaining hash matching databases of model weights to combat this. A cross-industry hash-index could be an initial step to create friction for users seeking to access or share deepfake models. We discuss the open policy questions associated with our findings and proposals.
\end{abstract}

\maketitle

\begin{figure}[t]
  \centering
  \includegraphics[width=1\textwidth]{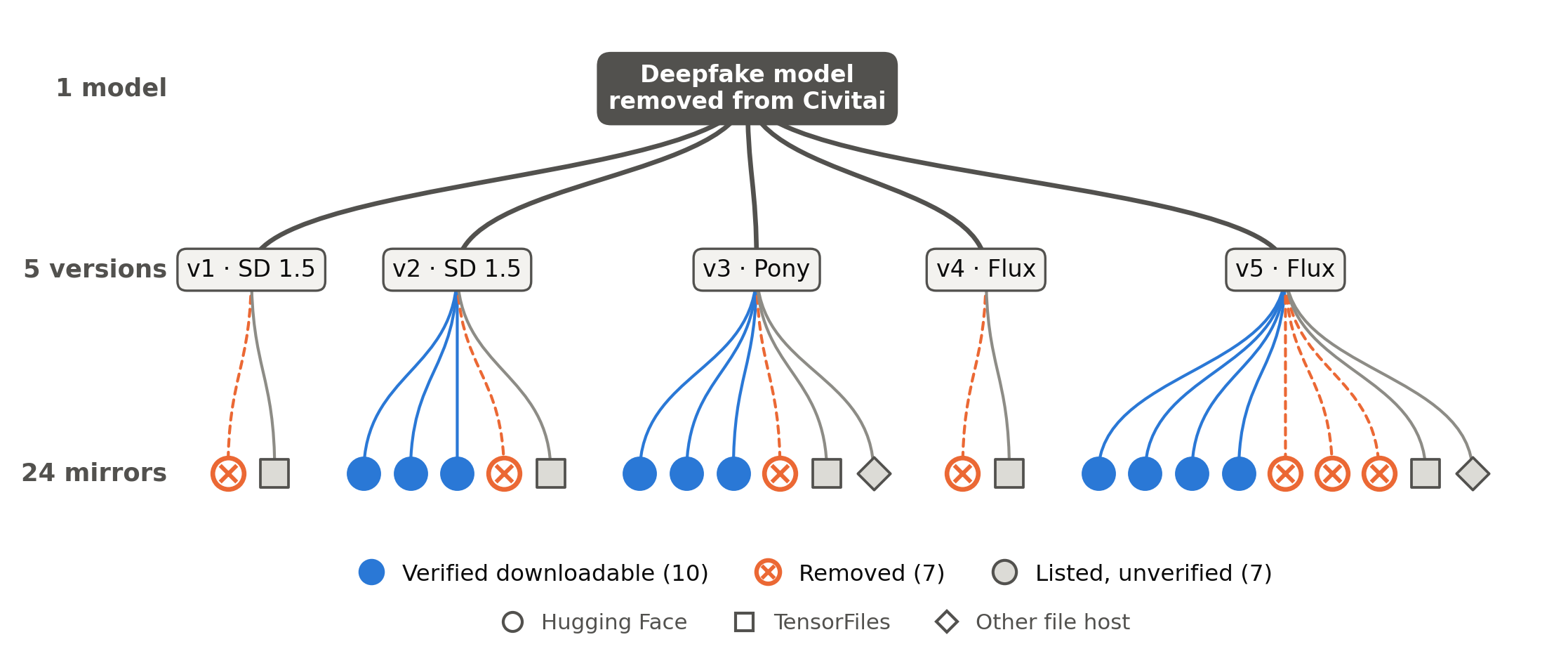}
  \caption{The Deepfake Hydra. One single example of the persistence of model weights intended to generate an identifiable individual. This model was removed from Civitai in May 2025, and had existed in 5 versions on the platform, (e.g. updates or versions targeting specific base models, such as Stable Diffusion (SD) 1.5). By utilising CivArchive's SHA-256 hash matching process we find 24 mirrors, or copies, of the model across multiple other hosting sites. We verified that 10 mirrors on Hugging Face are still downloadable, whilst Hugging Face had removed 7 other copies. The remaining copies are listed on hosting sites where verifying download status could not be conducted.}
  \label{fig:hydra}
\end{figure}

\section{Introduction}
Advances in diffusion models and reductions in cost of fine-tuning have made generating high-fidelity synthetic media increasingly accessible. This democratisation has simultaneously triggered a rise in the creation and distribution of deepfakes, or AI-generated depictions of identifiable individuals, often created without their consent \cite{Deloitte}. Deepfakes include the creation of AI-generated non-consensual intimate imagery (NCII), which has been found to primarily target women and children \cite{InternetWatchFoundation, IWF2026, UNwomen}. While hosted AI platforms can deploy inference-time enforcement approaches to mitigate risks of deepfakes, open-weights models can bypass these controls because model weights can run locally on user hardware. One driver of this growth for open-weights models has been the improvement of fine-tuned weights trained on depictions of specific individuals. Such weights are created via techniques such as Low Rank Adaptation (LoRA) adapters or textual inversion embeddings \cite{hu_lora_2021}. We refer to these custom identity-seeking weights as "deepfake models". 

In May 2025, following pressure from payment providers and the TAKE IT DOWN Act in the United States, one of the largest hosts for open-weights image generation models, Civitai, implemented a policy prohibiting any content targeting real-person likeness on its platform, including model weights \cite{Civitai_Policy, takeitdown2025}. This intervention was the first-known platform-wide effort to eradicate deepfake model weights at scale, with tens of thousands of models disappearing overnight. However, the impact of single-platform takedown is unclear and model weights could be available beyond the Civitai platform.

In this paper we conduct the first large-scale empirical audit of the persistence of open-weights deepfake models post-takedown. We follow a population of 34,439 deepfake models identified on Civitai before the takedown by leveraging a file hash matching approach via an indexing database, CivArchive. We answer three research questions: 

\begin{enumerate}
    \item To what extent do deepfake model weights remain accessible after a single platform's takedown?
    \item Through which platforms and mechanisms do surviving models continue to circulate? 
    \item What technical or regulatory actions could further curb the proliferation of deepfake models? 
\end{enumerate}

We find that while Civitai successfully purged 99.3\% of the studied models from its own platform, almost all (98.9\%) remain indexed online. 83.5\% of deepfake models have links to access them listed on third-party model hosting repositories, spanning 50,767 mirror files. These mirrors are primarily concentrated on TensorFiles and Hugging Face, and we verify that 18.7\% of deepfake models remain directly downloadable from Hugging Face. We find that subsequent platform enforcement is reactive. Enforcement by Hugging Face recorded on a single day removed over 4,400 model mirrors shortly after a news article reported that deepfake models were hosted on the platform \cite{maiberg_hugging_2025}. However, thousands of other copies remain untouched, and many more have since been uploaded. We refer to this phenomenon as the "deepfake hydra", where one removal of a deepfake model does not eradicate its access online, as it may be found in another location, or simply uploaded again. Figure \ref{fig:hydra} illustrates this problem, with one model removed by Civitai found to be mirrored across many other platforms. 

To counter the deepfake hydra, we propose shifting the burden of identification and enforcement from victimised individuals to hosting platforms via cross-platform hash registries. By adopting established norms from other industries such as child safety, platforms could utilise hash matching to detect and block known deepfake weights upon upload. This approach is imperfect, with exact hash-matching possible to evade by small changes to files, and some sites may not choose to comply with such takedown actions. However, this can increase friction for users finding this content. We analyse how different regulatory frameworks, from intent-based laws to identity-led rights approaches, could dictate the legal viability of cross-platform moderation. 

\section{Background}
The utility of open-weights generative multimodal models has recently accelerated thanks to model families such as Stable Diffusion, Flux, and most recently Qwen-Image \cite{wu_qwen-image_2025, noauthor_black-forest-labsflux1-dev_2026, rombach_high-resolution_2022}. While open-weights help community developers have greater control of models, and increase privacy of content by enabling entirely local storage, they raise distinct safety challenges compared with centrally hosted models. Hosted model providers can implement product-level mechanisms, such as filters, to prevent and detect the generation of content which is unlawful or violates platform policies. For example, when Grok was demonstrated to generate NCII content, the platform increased protections on the platform \cite{hayes_elon_2026}. In contrast, similar mitigations for open-models are easily bypassed as models are hosted locally on a user's device \cite{casper_open_2026}. This is in part due to the ability for users to adapt model weights via fine-tuning. Studies have shown that fine-tuning can compromise built-in safety of models \cite{lermen_lora_2024,hawkins_heterogeneous_2026, hawkins_effect_2024}. Fine-tuning has become particularly effective due to techniques such as low rank adaptation (LoRA) enabling models to be adapted to specific concepts without retraining all parameters of a model \cite{hu_lora_2021}. The rapid speed and low cost of creating LoRA adapters mean that image models can be adapted to a new concept with as few as 20 reference images and the process can take as little as 15 minutes on consumer-grade computing hardware \cite{hawkins2025deepfakesdemandriseaccessible}.

The ability to fine-tune models at such ease means that models can be adapted to any concept, including to the depictions of real people without requiring their explicit consent. This has been argued to be a "digital violation crisis" with individuals losing control of their image \cite{mishra_deepfakes_2026}. This issue is exacerbated in the context of the creation of non-consensual intimate imagery, with AI-generated NCII becoming drastically more common \cite{InternetWatchFoundation, IWF2026, morgan_backbone_2026}. AI-generated NCII and deepfake models more broadly have been shown to predominantly target women, with one study finding tens of thousands of fine-tuned deepfake models amassing almost 15 million downloads \cite{UNwomen, hawkins2025deepfakesdemandriseaccessible}. With model capabilities improving and expanding into modalities such as video generation, the surface area of non-consensual synthetic harms continues to widen \cite{kamachee2026videodeepfakeabusecompany}.

Open-weights models adapted for non-consensual media generation can be shared on platforms which allow users to upload and share model weights for others to download onto their own devices. This led to the rise in popularity of Civitai, one hosting platform. However, the platform decided to remove all known deepfake models it hosted in May 2025 \cite{Civitai_Policy}. This came in response to pressure from payment providers, and within days of the TAKE IT DOWN Act being signed \cite{takeitdown2025}. Whilst the TAKE IT DOWN Act did not expressly prohibit the hosting of deepfake models, instead focusing on non-consensual intimate deepfake content, Civitai took unilateral action to remove deepfake models. This intervention acts as a notable case study for the first large-scale platform intervention against open-weights deepfake models. While Civitai attempted to purge these models from its platform, open-weights binaries can be ported elsewhere. Once a file is downloaded, it exists independently of its origin host and can be continuously re-uploaded across secondary open repositories, cloud storage facilities, or shared on peer-to-peer networks. 

This notice-and-takedown approach follows similar approaches by other industries to tackle illicit content on online platforms. In social media, attempted deplatforming of harmful accounts by platforms has had limited success, with banned communities found to migrate to alternative platforms \cite{mekacher_systemic_2023, romero-moreno_notice_2019}. However, these platforms are often less popular, pushing these communities to harder-to-find locations online \cite{mekacher_systemic_2023}. Efforts to combat digital piracy have demonstrated that blocking individual index hosts has limited impact on reducing total infringement if alternative mirrors persist \cite{danaher_effect_2019, urban_notice_2017}. However, coordinated widespread access restrictions across platforms can reduce the extent content is accessed \cite{danaher_effect_2019}. In the context of deepfake NCII, one study found that the shutdown of one NCII-sharing platform, Mr. Deepfakes, led to the redistribution of deepfake content to other sites, rather than the disappearance of the content \cite{cuevas2026deepfakepornographyresilientregulatory}.

As a result, industry-wide mitigation efforts have been applied in domains where malicious content can migrate between platforms. For example, a hash matching consortium has been created to track, detect, and remove egregious child safety material by the National Center for Missing \& Exploited Children (NCMEC) \cite{thorn_how_2023}. NCMEC's database stores known hashes of prohibited content which can be accessed and contributed to by platforms in order to moderate content. Similarly, the Global Internet Forum to Counter Terrorism (GIFCT) maintains a shared industry hash database to enable platforms to automatically block flagged content at the point of uploading \cite{noauthor_gifcts_nodate, sullivan_algorithmic_2025}. StopNCII deploy hash matching to create federated blocklists of images and videos across social media platforms \cite{StopNCII, CenterforDemocracy}. In these cases, rather than a single platform being responsible for the eradication of content across the internet, platforms share information about egregious content in order to enable wide reduction of harmful content. While these frameworks target media outputs (e.g. images or videos), this content is detected using hashes of content. Such hashes could also be applied to any content, for example model weights. By creating cryptographic hashes of weights, for example using SHA-256 for exact hash matching, model weights can be identified if re-shared on wider platforms.

Prior work has not assessed whether platform-level enforcement actions impact the accessibility of model weights online, nor whether techniques such as hash matching could be used to detect and remove these weights. This paper aims to fill this gap by analysing and discussing the impacts of the Civitai model purge in 2025. 

\section{Methodology}
To quantify the persistence of deepfake models following a takedown policy, we construct a multi-stage empirical measurement pipeline. Our method evaluates a population of deepfake models found on the Civitai platform by Hawkins et al. \cite{hawkins2025deepfakesdemandriseaccessible}. We trace whether these models were removed from the platform, and where copies of their weights remain available elsewhere. All data was collected between 10 and 12 October 2026. 

\subsection{Population}
Our evaluation cohort consists of a dataset curated by Hawkins et al., of $N = 34{,}439$ models hosted on Civitai which were tagged with the \textit{Celeb} category when uploaded to the platform \cite{hawkins2025deepfakesdemandriseaccessible}. This tag indicates that a model is intended to generate images of identifiable individuals, and model types range from Low Rank Adaptation (LoRA) files, or adapters, to textual-inversion embeddings. For the purposes of this study, we refer to this population as "deepfake models". Each entry within the population dataset contains a model identifier and historical metadata (e.g. timestamp, creator account, download count). A single model can have multiple versions (for example, re-trained for different base models such as Stable Diffusion 1.5 or Flux), and each version can contain several files. In total, we analysed 40,710 versions of the 34,439 population of deepfake models which were found on Civitai. 

\subsection{Civitai}
To assess the status of the population on the origin site post-takedown, we utilise the live Civitai REST API \cite{civitai_rest_nodate}. For each model in the cohort our pipeline submits a HTTP GET request to verify its current availability on the site, categorising each item as available or removed. Requests which timed out or returned a server error were recorded as unresolved. For removed models, we record the deletion date reported by CivArchive (outlined below), which is the date CivArchive observed the removal, rather than a date published by Civitai. 

\subsection{CivArchive analysis}
Civitai is not the sole distribution platform for open-weights models. To determine whether deepfake models remain accessible elsewhere we use CivArchive, an independent archive that indexes model meta-data and locates copies of model files across the web. CivArchive identifies copies of weights by analysing unique cryptographic hashes of files via SHA-256 strings. A copy of weights on another site will only appear on CivArchive if the file's bytes are identical. 

For every model in our population we retrieved CivArchive's record of model versions, and for each file in each version, we assess its SHA-256 hash, file size, and list of known copies along with URLs and any flags provided by CivArchive (e.g. indicators of whether a file has since been deleted). These records provide two types of sources of distributed weights:

\begin{itemize} 
\item \textbf{Mirrors:} A mirror is a copy of one model's weight file found via a URL on a hosting site other than Civitai. We count each model-URL pair once, and exclude any files that are not model weights. Mirrors can be found on model hubs (e.g. Hugging Face), file hosting sites (e.g. TensorFiles), or peer-to-peer distribution networks (e.g. CivitasBay). A mirror is counted if CivArchive matches the SHA-256 hash of a model weight file to a copy found on another host. Almost all mirrors (98.7\%) are a URL link to a file download, with the remaining 678 being copies hosted on online generation platforms where identical weights can be used to directly generate images. For more details see Appendix \ref{app:mirrors}.
\item \textbf{Alternative Platforms:} For some models, CivArchive indexes and redirects users to another platform where a model can be found. This predominantly consists of image generation services such as SeaArt. These listings carry no file URL or per-file hash, so we cannot confirm if the exact weights are downloadable. As a result, we report these separately and do not count them as mirrors. 
\end{itemize} 

Our analysis primarily focuses on mirrors as verifiable sources of model weights, in total analysing 50,767 mirrors across the 34,439 population of models. 

\subsection{Platform analysis}
To establish whether mirrors are truly accessible rather than broken download links, we check every Hugging Face mirror ($N = 21{,}379$). Hugging Face is the second largest host of indexed mirrors, whilst TensorFiles, the largest host, disallows automated probing of files. In lieu of automated review, we manually inspect a representative sample of 100 TensorFiles mirror download links and report on their accessibility. 

For each Hugging Face mirror, we issue a HEAD request and an 8-byte range request to the file's download endpoint to confirm the file is still active, with no files downloaded at any time. For each file, Hugging Face reports the size and SHA-256 hashes. A mirror is classified as active, or "live", only if the endpoint resolves, the hash matches between platforms, and file sizes are consistent. Mirrors that were not identified as live were categorised as either disabled by Hugging Face, contained within a private repository, or as no longer existing for an alternate reason (e.g. removed by a user). To validate CivArchive's deletion flag, also used to estimate a date of removal, we compared them with our own analysis of Hugging Face mirrors. For each live mirror we record the date of the last commit to that file within the repository's file listing. 

We further analyse the specific repositories containing mirrors on Hugging Face in order to discern characteristics of hosts. We find 2,373 unique repositories which host at least one mirror, and record meta-data including its creation date, model card status, tags, and likes, and how many different models the repository holds. We differentiate between repositories which contain a singular model, compared with small collections of 2-9 models, and mega-repositories of 10 or more unique models in one space. We separate based on models rather than mirrors to identify whether targeting specific repositories can entirely eradicate access to specific deepfake models. To measure how surfaceable models are, we conducted a search of the Hugging Face Model Hub for a random sample of model names ($N = 579$) and recorded whether a repository containing that model could be found in the first 100 results. 

\subsection{Availability}
Using this meta-data in total, we are able to classify each model within our population into the following categories: (a) at least one copy is verified downloadable on Hugging Face, (b) at least one file mirror is listed but not verified (e.g. listed on TensorFiles), (c) a model is listed on an alternate platform, but no directly accessible mirror exists, (d) file mirrors were found, but all had been removed, or (e) no known copy could be found.

\section{Results}

\begin{figure}[t]
  \centering
  \includegraphics[width=1\textwidth]{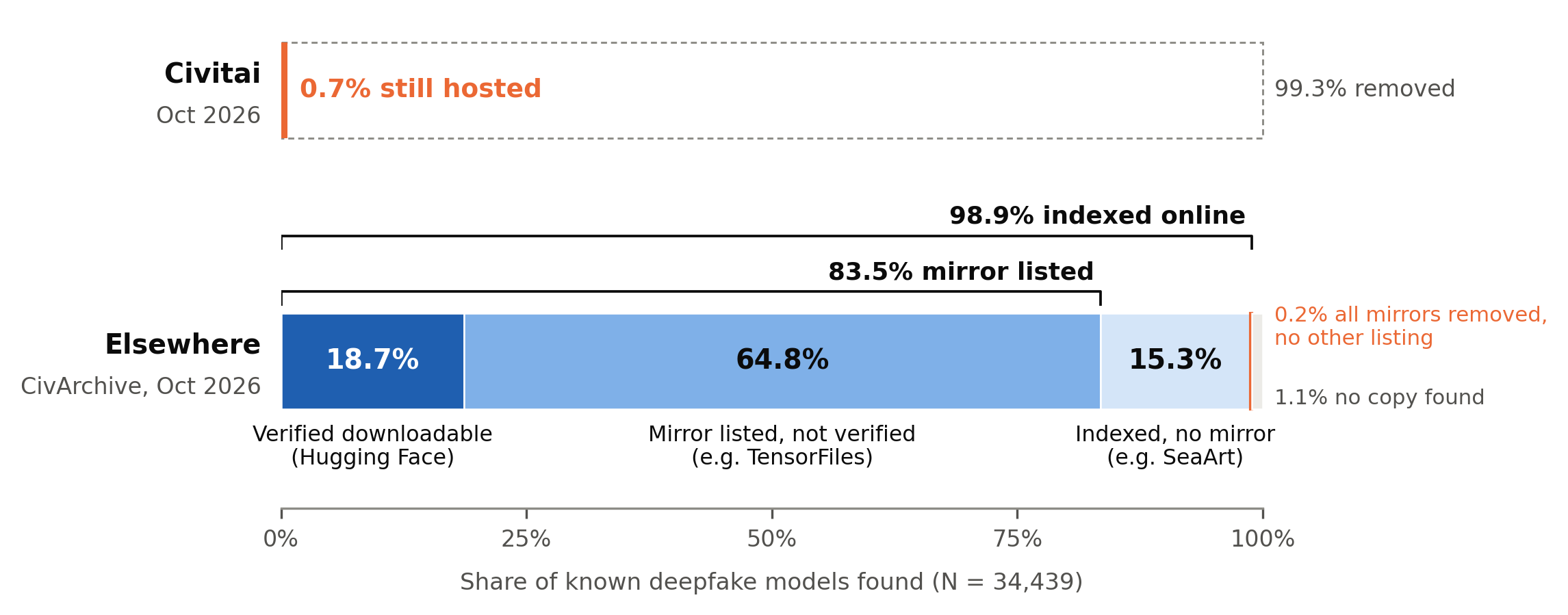}
  \caption{The illusion of removal: While Civitai achieved a 99.3\% platform purge of the 34,439 deepfake models previously identified, preservation of mirrors on other platforms leave most still listed as available. We find hash-identical mirror files for 83.5\% of models indexed on CivArchive. We verified download links for all Hugging Face links. A further 15.3\% were indexed on CivArchive with links directing towards platforms where direct generation of images using a specified model could be conducted, rather than weights downloaded. A full breakdown of model availability can be found in Appendix \ref{app:availability}.}
  \label{fig:illusion}
\end{figure}

\subsection{Civitai removal impact}
Figure \ref{fig:illusion} demonstrates the platform-level success of the Civitai removal policy. Of the 34,439 likeness models studied, 99.3\% are no longer available on Civitai. Of the remaining models not confirmed removed, a qualitative review suggests some may be false positives - manually labelled as a "Celeb" model by a user who uploaded the model, but not appearing to intend to generate identifiable people. Of the models removed, the vast majority (89.3\%) were recorded as deleted on a single date, 23 May 2025, at the same time that Civitai announced its policy on the "Removal of Real-Person Likeness Content" \cite{Civitai_Policy}. This suggests that Civitai was largely successful in removing known deepfake content from their site.

\subsection{Do models survive?}
Removing weights from one website does not necessarily mean that they are no longer available elsewhere, with these models previously being downloaded almost 15 million times from Civitai \cite{hawkins2025deepfakesdemandriseaccessible}. This means anyone with their own copy of the weights could theoretically re-share them via other platforms. Of the initial population of 34,439 models, Figure \ref{fig:illusion} shows that just 1.1\% (380) were not identifiable at all on CivArchive, and a further 53 models (0.2\%) had been indexed but all known access links had been removed. A further 15.3\% (5,259) models survived only via alternate platform listings, where we do not identify hash-matched direct download links. These are mostly found on SeaArt, the online generation platform. We found that for the remaining 83.5\% (28,747) at least one hash-identical mirror could be identified, almost all with a direct download link. We confirmed that 6,429 (18.7\%) were verifiably downloadable, acting as our lower bound of true persistence of deepfake model weights, whilst the remainder have associated download links that have not individually been verified due to permission limitations. Appendix \ref{app:availability} breaks down availability of all models within the study in more detail. 

We also observe that not all models are equal. We find two deepfake models each associated with more than 100 mirrors across platforms. However, for 61.1\% (21,030) of all deepfake models we only found a single mirror file, with only 186 models being associated with more than 10 mirrors. This suggests that some models may be easier to eradicate than others. A full breakdown of mirrors per model can be found in Appendix \ref{app:mirrors}.

\begin{figure}[t]
  \centering
  \includegraphics[width=0.8\textwidth]{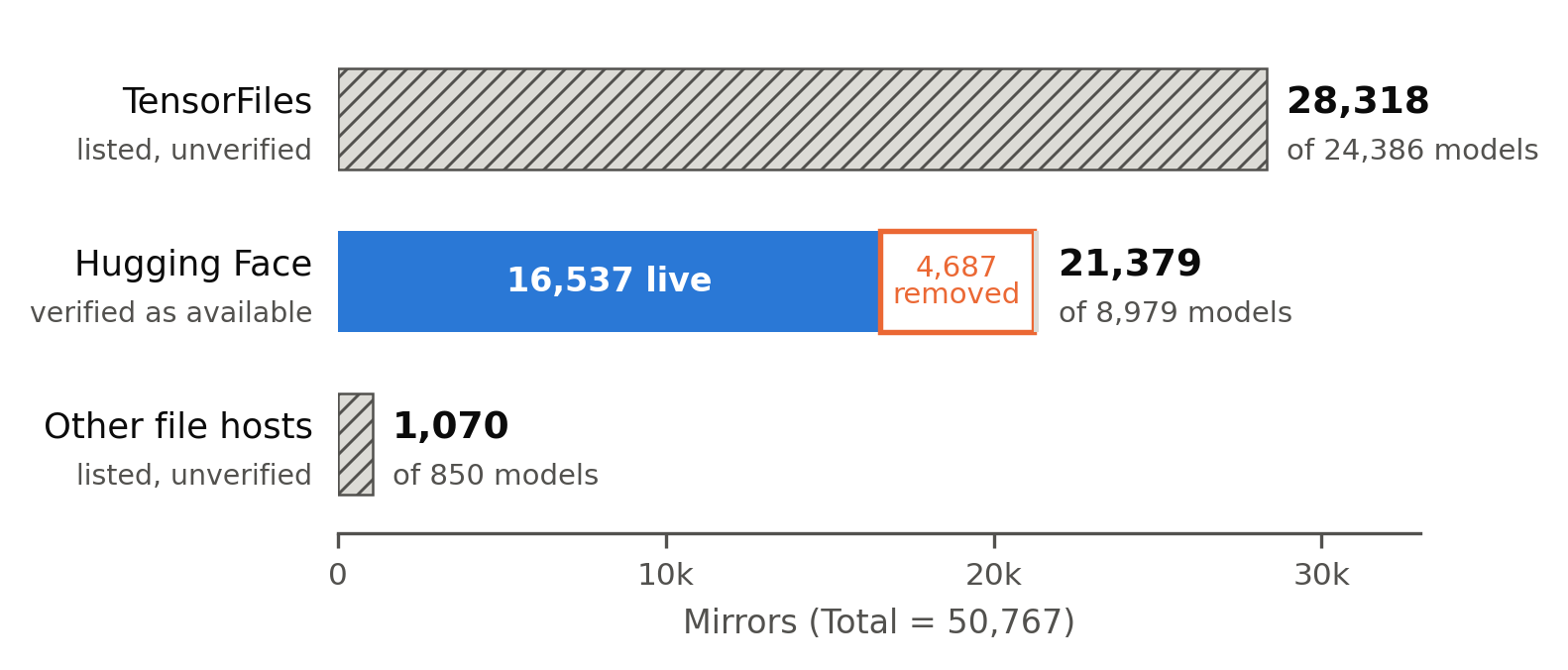}
  \caption{Mirror platform distribution: We find 50,767 mirrors of the initial 34,439 population via CivArchive's SHA-256 matching process, mainly concentrated on the TensorFiles and Hugging Face platforms. We note that Hugging Face has removed a portion of these files, with the majority identified on the platform still remaining available to download.}
  \label{fig:mirrors}
\end{figure}

\subsection{Where are the mirrors?}
This raises the question of which platforms host deepfake models today, and to what extent has proliferation continued after the Civitai action. Figure \ref{fig:mirrors} shows the distribution of the 50,767 mirrors identified through SHA-256 hash matching. These mirrors are most commonly found in two locations: TensorFiles (28,318 mirrors across 24,386 models) and Hugging Face (21,379 mirrors across 8,979 models). TensorFiles is a cloud storage and file-sharing platform developed for hosting AI model weights reliably, whilst Hugging Face provides a range of tools for model developers, including a Model Hub where repositories containing model weights can be shared. Copies can also persist across multiple hosts, with a third of the live files on Hugging Face also found on TensorFiles. 

\subsection{Platform analysis results}
Whilst TensorFiles is the largest mirror host, we were unable to analyse each file in depth due to platform permissions. Instead, we manually reviewed 100 download links to gauge whether this sub-population appeared accessible. All of the 100 links we reviewed were still active, and we additionally observe that no TensorFiles links are flagged by CivArchive as deleted. Despite this, to be conservative we list all TensorFiles mirrors as unverified, focusing analysis on the Hugging Face files.

For all links to Hugging Face mirror files, we were able to verify whether download links were accessible and functional. We found 21,379 mirrors on this platform, spanning 8,979 unique deepfake models. However, not all still remain. We find that 16,537 (77.4\%) of mirrors uploaded to Hugging Face are still live, spanning 2,232 repositories and 6,429 models. We observe that 4,687 mirrors associated with our population of deepfake models, just over one in five, have been removed from the platform. 

\begin{figure}[t]
  \centering
  \includegraphics[width=1\textwidth]{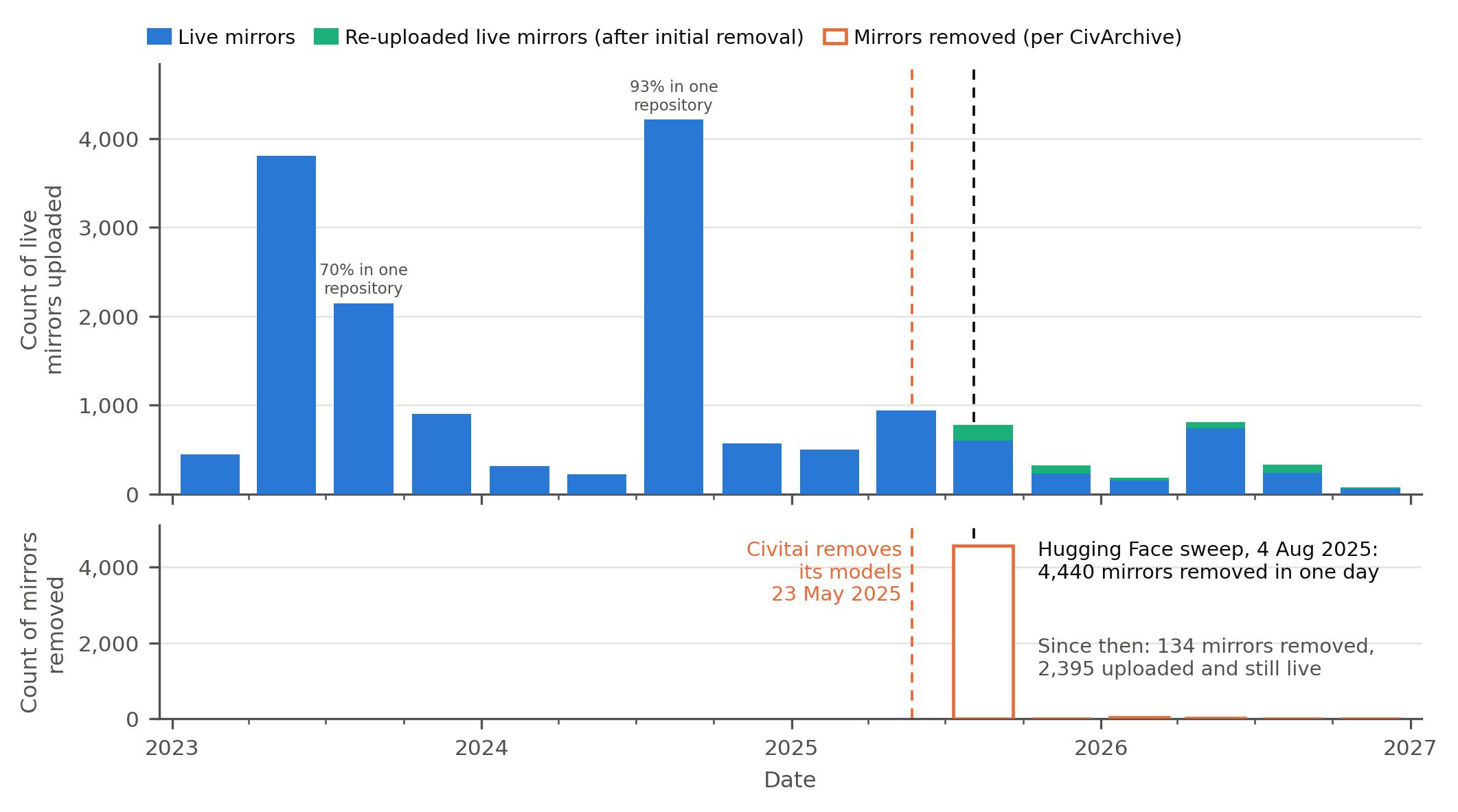}
  \caption{Timeline of deepfake model uploads and removals on Hugging Face. We find most mirrors were uploaded to the platform before the Civitai removals, suggesting mirrors were already spanning multiple platforms by the time of this action. We also see limited, targeted enforcement action from Hugging Face, mostly occurring on one date in 2025, following a news story observing that deepfake models were present on the platform \cite{maiberg_hugging_2025}. Green: mirrors re-uploaded after the sweep of models, with removals failing to keep up with the pace of uploads. Only mirrors still live can be dated, so uploads removed in the sweep are not shown.}
  \label{fig:timeline}
\end{figure}

Mapping models by upload and removal date over time gives insight into how enforcement is handled on the platform. Figure \ref{fig:timeline} plots the upload date of all live mirrors on Hugging Face since 2023, per quarter, along with the date of when mirrors were detected as removed by CivArchive. Notably, it shows that 80\% of live mirrors on Hugging Face predate Civitai's purge, suggesting these models did not migrate uniformly to Hugging Face after this occurrence, but instead models were already hosted in multiple places, making single-platform removals limited in success.

This timeline also shows the reactive nature of Hugging Face's enforcement against the deepfake models we observe. 4,440 (95.9\%) of CivArchive’s deletion records fall on a single day, across 34 repositories. This occurred just two months after the Civitai purge, and shortly after 404 Media reported that Hugging Face hosted over 5,000 deepfake models \cite{maiberg_hugging_2025}. We also find enforcement targeted specific types of deepfake models. LoRA adapters have been the primary subject of enforcement, with 37.6\% of all LoRA mirrors on Hugging Face removed, whereas almost no action has been taken against embedding-based deepfake models. Where enforcement has occurred it appears to have been successful. Of the 8,979 deepfake models with a Hugging Face download link, 28.4\% had been successfully removed from the platform, with no live copy remaining on the platform. For models where at least one mirror was removed, 82.8\% no longer had a single live copy at all on Hugging Face. However, this apparent reactive approach is not perfect. Since the initial sweep, a further 2,395 mirrors have been uploaded to Hugging Face, with around 1 in 5 uploads matching a mirror previously removed by Hugging Face. During the same period, just 134 additional mirrors have been flagged as removed, signalling difficulties in tackling regrowth. 

\begin{figure}[t]
  \centering
  \includegraphics[width=0.6\textwidth]{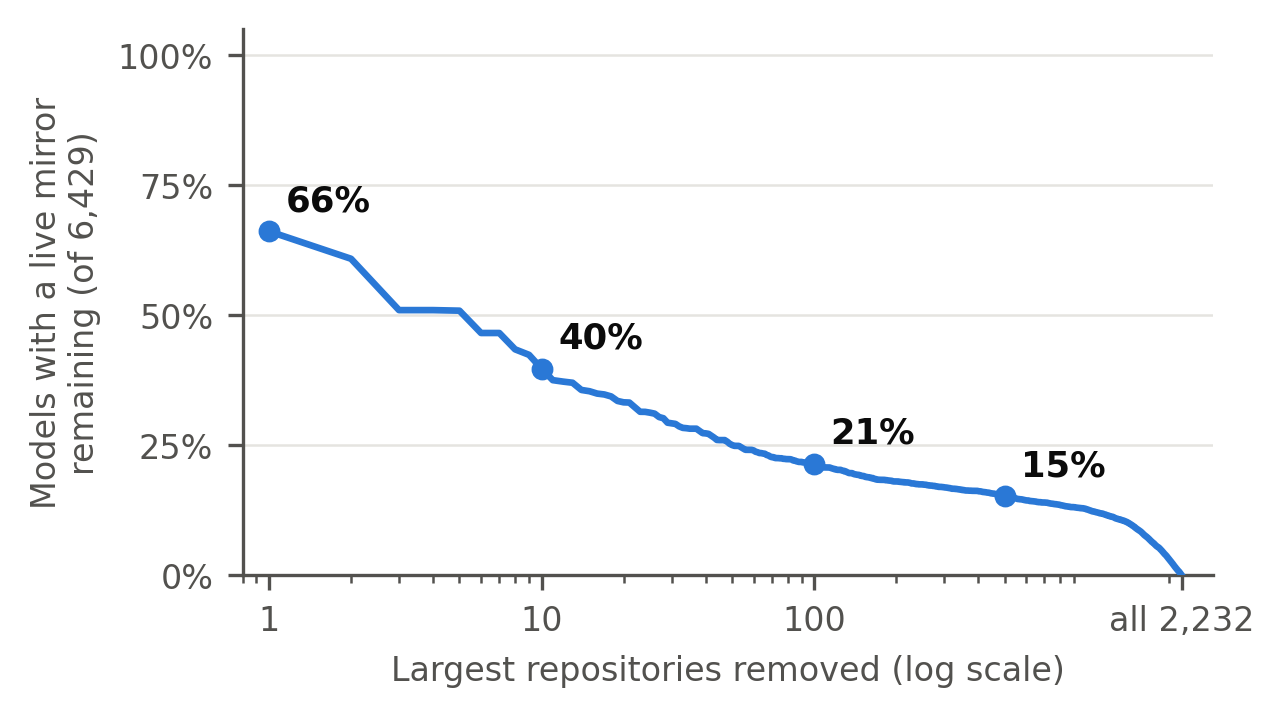}
  \caption{Impact of removing the largest repositories of deepfake model mirrors. We find that removing the single-largest repository of mirrors on Hugging Face would remove access to 33.9\% of all deepfake models found on the platform. However, there is a subsequent long tail of smaller repositories, making total removal via repository checks challenging.}
  \label{fig:repos}
\end{figure}

Hugging Face's enforcement to-date appears to be based on identifying known large repositories containing deepfake models, with 34 repositories being the subject of removal. Figure \ref{fig:repos} assesses the impacts of continuing this repository-led approach. If the single largest repository of identified deepfake models was taken offline, this would remove access to 33.9\% of all live deepfake models found on Hugging Face. Removing the ten largest would remove access to 60.3\% of live models. However, even if the largest 100 repositories were removed, 21.4\% of models would remain, with a long tail of small or single-model repositories. 

This suggests deepfake models may be difficult to eradicate by conducting removals based on repositories. We explore this further by utilising the Hugging Face search tool in an attempt to manually surface mirrors we found via hash matching. The Model Hub search tool is conducted at the repository-level, and we observe that many repositories containing deepfake model mirrors have generic titles, with specific mirror files sitting underneath these. In a sample of 579 deepfake models, we found that searching Hugging Face for the known model name returned a repository containing a mirror of that model within the first 100 results in only 4\% of cases. Meanwhile, for 76\% of live mirrors, model names are found exclusively in file names of mirrors, not in repository names. Similarly, data about repositories is often sparse, with three-quarters of repositories which contain deepfake model mirrors holding no model card. These patterns suggest that finding known deepfake models via repository searching is difficult. This also highlights the difficulty of placing the burden of identification on individuals who are depicted in deepfake models. An individual would need to identify each individual mirror and report this to the platform host, however these can be very hard to find without access to specific hashes. 

\section{Discussion}
\subsection{Policy approaches}
\label{policy}
Our results demonstrate that known deepfake models remain available after Civitai's removal, mostly as files hosted by third parties and retrievable through an index. Whether anyone is obliged to act on these copies depends on whether the law treats the \emph{files themselves} as unlawful, and the requirements placed on the services that host and index them. Whilst non-consensual intimate imagery is prohibited in many regions, this does not necessarily stretch to model weights themselves, particularly where weights alone cannot prove sexually explicit capability or intent \cite{takeitdown2025,duaa2025s138,EU_directive_2024}. We observe three potential approaches to regulate weights, which would determine how platforms and policy-makers might enforce against them in future. 
 
The first approach is through focusing on \emph{intent}. In the United Kingdom, it has been an offence since June 2026 to make or supply a "thing", expressly including a program or information in electronic form, for use as a generator of purported intimate images, judged by what a reasonable person would consider it made or supplied for~\cite{cpa2026s99}. This affects the creators of deepfake models, the uploaders to platforms, and the platform hosts themselves. Police guidance explicitly includes fine-tuned AI models as in-scope, and points to signals such as a tool's name and how it is advertised to understand intent \cite{homeoffice2026guidance}. Our results show that such signals can be hard to establish from weights alone, with model cards often missing, and many models consisting of a single weights file without descriptive information. However, prior work has established that these models can include indicators of intent to generate intimate imagery, via model names, tags, descriptions or other meta-data \cite{hawkins2025deepfakesdemandriseaccessible}. If intent can be established via information associated with one mirror, the same intent could be attributed to all mirrors of the same model.
 
The second approach rests on \emph{foreseeable capability}. From 2 December 2026, the EU AI Act prohibits AI systems that generate non-consensual intimate imagery, including systems for which such output is reasonably foreseeable without adequate safeguards~\cite{AIActArt5}. This avoids the need to prove intent. However, capability comes from a combination of the adapter file and the base model it is combined with, and the prohibition applies to AI \textit{systems}. Whether a single adapter file, downloaded and run locally, is an AI system placed on the market by whoever uploaded it is not clear. Additionally, whether non-consensual intimate imagery is foreseeable would likely require direct testing for this content. Despite this, like with intent, foreseeable capabilities can also be inferred from meta-data associated with mirrors, enabling some enforcement from file information alone.
 
The final approach is to judge the weights on \emph{identity}. The proposed federal NO FAKES Act in the United States seeks to create a broad right against unauthorised digital replicas, regardless of their contextual capability~\cite{nofakes2026}. Similarly, Tennessee's ELVIS Act creates liability for anyone who knowingly distributes or makes available a tool whose primary purpose is to reproduce a particular, identifiable individual's likeness without authorisation ~\cite{ELVIS}, and Denmark has introduced an extension to copyright law to grant people rights over their image \cite{Kartunnen-Denmark}. The identity approach requires establishing that a model can generate an identifiable individual. Currently, this is commonly done in the model name field, though such regulation could lead to further attempts to obscure models. However, this would also make the models harder to find for users. This makes identity the easiest test to apply for action against deepfake models at scale, but the approach is also the most restrictive. 

\subsection{Platform policies}
Existing legal frameworks do not necessarily prohibit indexing sites, such as CivArchive, or hosting platforms like Hugging Face, from hosting the models identified in this study. Whilst proposed regulation does aim to include this in the future, platform policies could still proactively enforce against these models, as demonstrated by the initial Civitai removal of the population of models under assessment. 

CivArchive and TensorFiles do not have externally released platform policies, however Hugging Face publish a content policy \cite{hf2025contentpolicy}. This policy restricts "Sexual Content used for harassment, bullying, or created without explicit consent". This covers sexual images of real people, but does not expressly address models designed to reproduce a real person's likeness, which are tools rather than the content itself. The policy describes enforcement as case-by-case review of user reports, making no mention of any automated monitoring process, or attempts to prevent re-uploads. This puts the onus on individual users to identify every example of content which violates this policy, and reporting this to Hugging Face. 

Our findings are consistent with this reactive model. Hugging Face’s largest intervention, in which 4,440 copies in 34 repositories were flagged as deleted on a single day in August 2025, followed press reporting that more than 5,000 models of real people removed from Civitai had been uploaded to the platform \cite{maiberg_hugging_2025}. Meanwhile, 2,232 repositories still hold live copies, and new mirrors have continued to appear since that date. As a result, Hugging Face has shown it will act against these models, but its action has so far been reactive and limited in scope.
 
\subsection{What can be done?}
Our results show that open-weights files proliferate across platforms, are hard to find through simple searches, and are not clearly prohibited by existing law or platform policy. They also show that removal currently depends on reactive, one-off actions, which leaves the burden of finding each copy on the people depicted, who would have to locate and report every copy of a model of themselves, across hosts, indefinitely. The model in Figure~\ref{fig:hydra} alone has 24 copies on three hosts, underlining this issue. We propose three complementary interventions that shift this burden onto the services best placed to carry it.

\paragraph{Technical proposals.} This study has utilised CivArchive's hash matching approach to identify the continued existence of deepfake mirrors. Just as this technique can be used by the community to follow and access model weights, it could similarly be used to track and remove weights from platforms proactively. Every live file found on Hugging Face matched a SHA-256 hash recorded for the original Civitai file (by design, per the CivArchive hashing methodology). Even accounting for every hash of every model within this study, the size of a repository of hashes is extremely small (around 1MB). This means that hash matching repositories could be stored and used for known weights which are against platform policies or state regulations, and could regularly be used to sweep platforms to remove such content.

Matching is also cheap to deploy in practice. Hugging Face already computes and serves the SHA-256 of every large file stored on the platform, which is how this study verifies copies without downloading them. This means that checking uploads against a list requires no new computation for the platform. A list could be checked at upload, to stop re-uploads of any known prohibited models, and could be run periodically against existing repositories, to catch copies uploaded before a hash was added to the list. This would also enable platforms like Hugging Face to detect and prevent the re-upload of known deepfake models to their platform. This also follows established hash-matching practices for NCII images and videos, child sexual abuse material, and online terrorist content, where platforms can enforce against content without directly accessing the original content \cite{thorn_how_2023, noauthor_gifcts_nodate, StopNCII}. 

However, exact hashes can be evaded by changing just a single byte within a file, for example by editing a file's metadata slightly \cite{CenterforDemocracy}. This evasion however also provides friction for the evaders - as altered files will fall out of CivArchive's index and make it harder for other users to find. As a result, exact matching adds friction to both uploading and finding these models, even if it will not categorically stop a determined actor. Hashing approaches which are more robust to small changes can tackle this. Perceptual hashing has been proposed for detecting copies of convolutional neural network models \cite{chenhashing}, while SimHash-based fingerprinting has been proposed for tracing LLMs \cite{xu_behavioral_2026}. Hash repositories also only work for model weights which have already been identified as prohibited by a regulation or a platform policy, meaning identifying new models requires further effort. This means a database requires active management, and the ability to submit new content. Whether a model can generate deepfake content, or other forms of harmful content like NCII, may be difficult to establish from meta-data itself. This may require efforts to conduct direct testing of models to establish harms, which could include non-generative evaluation mechanisms to prevent the creation of new harmful material  \cite{suriyakumar2026evaluationgenerationnongenerativeassessment}. As a result, hash lists should be understood as a floor for action, an initial line of defence, rather than a complete solution.

\paragraph{Regulation.} 
Deploying a shared hash list requires clear policy defining the inclusion criteria for models. As discussed in Section \ref{policy}, it is often impossible to tell from a file whether a deepfake model will be used to generate sexual imagery, with capabilities depending on the base model it is combined with, and the specific imagery used to create the weights. If proposed regulation, like the NO FAKES Act, is successful then judgement against deepfake models will focus on whether \textit{identity} of generations can be established - making enforcing against existing deepfake models easier to adhere to. Following this rights-based model, indexes, like CivArchive, could also be required to comply with removing known deepfake model mirrors. The European Court of Justice has demonstrated this in the case of copyright law, where linking to copyright infringing content can itself infringe law \cite{gsmedia2016}. Similarly, in the United Kingdom courts have required that internet services must maintain and block lists of known copyright-violative sites dynamically as streams move \cite{faplbt2017}.

If identity-led policy does not pass, platforms or consortia could focus hash lists on models proven to be capable of generating sexual content, for example via sandboxed evaluations, content reported by users, or via evaluation-without-generation techniques. Models identified via these mechanisms could subsequently be added to shared hash lists. However, hash-sharing also has governance risks, with lists potentially expanding in scope without public scrutiny, and decisions sitting with a small group of companies with little route to challenge an entry \cite{gorwa2020algorithmic, douek2020cartels}. A hash list for model weights should therefore be maintained by an independent body, with published criteria for inclusion, a process for appeals, a route for individuals to submit models of themselves, and regular transparency reporting. The list itself should not be public, as this could provide a directory, similar to CivArchive, of the models it would aim to remove. 

\paragraph{Platforms.} 
Platforms do not need to wait for legislation to arrive. Hugging Face's content policy could explicitly state that models built to reproduce a real person's likeness require explicit consent, rather than relying on reactive reports from individuals. Hugging Face's prior action against deepfake models shows the platform is willing to act against them. As such, proactive identification of deepfake models and repositories containing them, including via hash matching, could be implemented today. This would not reach hosts that choose not to cooperate. Prior literature and our results both indicate that restrictions on a single platform are unlikely to completely remove content \cite{danaher_effect_2019}. Single platform action also makes shared hash lists challenging, where inclusion criteria may be difficult to agree without regulation. Despite this, platform action can prevent the content surfacing on their site, and can increase friction for new users. This could lead to deepfake model weights being driven to lower-trust and less-frequently visited online spaces, reducing their pervasiveness. 

\section{Limitations}
Our empirical analysis of this paper is inherently limited by both our initial population study, and what can be found via direct hash matching using CivArchive's index. The population of this study consists of models tagged as "Celeb" on one platform in January 2025. This means any models created since this date, or models not uploaded to Civitai or tagged as Celeb at this time, would not be counted within the study - meaning the number of deepfake models is likely to be drastically underestimated. Additionally, copies not found by CivArchive, such as files shared privately, or via cloud drives, messaging groups, or hosts not crawled, are entirely invisible to us. Therefore, our count of known mirrors should be considered a lower bound, and "no known copy" does not mean that no copies exist anywhere. Because this approach also relies on exact hash matching, CivArchive can also not track files where bytes have been altered, meaning any similar but not identical files are not counted within this study. The methodology was also limited by which files could be verified as accessible at the time of study. TensorFiles, which was found to hold most listed copies, disallows automated access to files, and therefore our analysis focused predominantly on Hugging Face as the second largest hosting platform. We also did not verify alternative platform listings, such as SeaArt, where CivArchive indexes but redirects a user to an alternative site. By design, we do not conduct generation of content using the models due to ethical concerns, so we can make no claims about which models effectively generate the intended individuals, or can produce sexually explicit imagery.  Our proposals are limited, as discussed, by uncertainty in the emerging policy landscape, the ability of technical solutions to be robust to actors seeking to evade them, and the challenge of actors on less established platforms less likely to adhere to regulations. However, the intention of these proposals is to increase friction of model access, rather than to completely eradicate potential deepfake models. 

\section{Conclusion}
Thousands of deepfake open-weights models disappeared from the Civitai platform almost simultaneously in May 2025. By following their fate more than a year later, we find that the removal worked on the Civitai platform, which no longer hosts 99.3\% of known deepfake models. However, the action did not eliminate their availability online. Using CivArchive's hash matching index, we found 50,767 copies of these models on other hosts, mostly via TensorFiles and Hugging Face, with hash-identical mirrors still listed for 83.5\% of the initial model population. Hugging Face's own enforcement illustrates both the potential and limitations of one platform taking limited action. Enforcement action recorded on one day in August 2025 removed 4,440 mirrors, most of which have not returned to the platform. However, thousands of mirrors were untouched, and new copies have continued to appear since. The surviving mirrors can be difficult to find through Hugging Face's own search mechanisms, while remaining easy to locate for anyone using a hash index. This problem is what we call the deepfake hydra - when one copy is removed, others remain or can appear elsewhere. Addressing this requires shifting the burden away from impacted individuals. The same hash technology used to track models could instead enable cross-platform coordination to block them. While technical mitigations depend on actively governed hash registries and clearer legal frameworks, a hash-matching regime could significantly increase friction, disrupting deepfake model distribution mechanisms and curbing their pervasiveness online. 

\newpage

\section*{Acknowledgements}
The authors would like to thank Inga Campos and Scott Pope for their helpful feedback on the manuscript. Brent Mittelstadt and Chris Russell’s contributions to this work have been supported by the ERC Horizon project DVPS (101213369) and through research funding provided by the Wellcome Trust (grant nr 223765/Z/21/Z), Sloan Foundation (grant nr G2021-16779), Department of Health and Social Care, EPSRC (grant nr EP/Y019393/1), and Luminate Group. Their funding supports the Trustworthiness Auditing for AI project and Governance of Emerging Technologies research programme at the Oxford Internet Institute, University of Oxford. During the course of this work Will Hawkins held an employed position at Google DeepMind.

\section*{Ethics and Privacy Statement}
This study was reviewed and received approval from the University of Oxford’s Central University Research Ethics Committee,
application ID 3988160. The work concerns models built to generate images of identifiable people, many targeting women, and many used or intended for non-consensual intimate imagery. As a result, there are various ethical challenges we sought to mitigate through the design and execution of the research. We ensured that throughout the study we did not download any model file, or generate or view any image produced by these models. Our collection from Civitai and CivArchive was limited to metadata (identifiers, hashes, file sizes, dates and links to copies), and did not retrieve any preview images. We also collected data only from publicly accessible pages, and followed each service's published restrictions on automated access. We do not name any person depicted by a model, or provide any model names or account identifiers, anonymising Figure \ref{fig:hydra}, and reporting results in aggregate. We also considered whether describing how copies of these models are identified is a dual use risk, however we judged this risk to be small as this methodology relies on the existing dataset of known Celeb models, and CivArchive is publicly and already widely used within communities sharing models. In the interest of responsible disclosure, the paper was shared with Hugging Face in advance of publication. 

\section*{Generative AI Usage Statement}
We used Claude Opus 5.5 to iterate and review the analysis code deployed in this paper. We additionally used Claude Opus 5.5 and Gemini Flash 3.6 to improve visualisations of both tables and figures within the paper, and to provide readability and grammar feedback on written drafts. All code was subsequently manually reviewed and executed by the lead author, and the paper was written entirely by the authors.

\bibliographystyle{ACM-Reference-Format}
\bibliography{dh-bib}

\section{Appendices}

\appendix

\section{Model availability}
\label{app:availability}

Figure \ref{fig:illusion} visualises the breakdown of deepfake model availability. Table \ref{tab:classes} breaks this down in more detail between the different categories captured within this paper.  

\begin{table}[h]
\caption{Total availability of studied deepfake models.}
\label{tab:classes}
\small
\begin{tabular}{p{12cm}rr}
\toprule
Definition & Models & \% \\
\midrule
Verified downloadable: ($\geq$1 Hugging Face copy live) & 6{,}429 & 18.7 \\
Download link listed, not verified: $\geq$1 mirror on a host not probed (e.g. TensorFiles) & 22{,}318 & 64.8 \\
Alternative-platform listing only: no live hash-matched mirror, but listed on another platform & 5{,}259 & 15.3 \\
Mirrors existed but all have been removed, with no alternate listing & 53 & 0.2 \\
No known copy found & 380 & 1.1 \\
\midrule
Total & 34{,}439 & 100 \\
\bottomrule
\end{tabular}
\end{table}

\section{Mirrors}
\label{app:mirrors}

In this paper we refer to a mirror, or a copy, as a URL listed on CivArchive which refers to a hash-matchable file on another platform of a known verified deepfake model initially found on Civitai. Each URL associated with a model is counted only once, even if a model may have multiple versions associated with the same URL. Files that are not model weights (e.g. configuration files) are excluded. For each model we retrieved CivArchive's record of versions, and of every file within each version, with the file's SHA-256 hash and the mirrors CivArchive lists as associated with it. In total, the 34,439 models comprise 40,710 versions (e.g. the same weights but intended to be utilised for a different base model, such as different variants of Stable Diffusion). In total we find 50,767 mirrors of 29,331 models.

Table~\ref{tab:hosts} outlines mirrors by different hosting platforms. Almost all (50,089, or 98.7\%) are links to a file that can be downloaded, for example on file hosts and model hubs, or through torrenting. The other 678 (1.3\%) are found on TensorArt and TensorHub, direct online image generation platforms. CivArchive successfully matches the hash of the file to these generation platforms, so the weights are verifiably identical, but the platforms do not necessarily offer the weights to download, instead acting as a direct generation service. We count them as mirrors because the precise weights are usable. Mirrors on Hugging Face were all probed, whilst TensorFiles disallows automated access to its files in the platform's \textit{robots.txt} file, so mirrors there are reported as listed, but not verified. However, we conduct a manual scan of 100 TensorFiles links and find that all 100 successfully lead to a site where weights can be downloaded (and do not appear to have been removed). We do not conduct verification of other platforms due to the small number of mirrors found on platforms beyond Hugging Face and TensorFiles. 

\begin{table}[h]
\caption{Mirrors by host. A model can have mirrors on several hosts, thus the model column does not sum to the total number of unique models within the study. Hosts listed with an asterisk indicate a platform where mirrors are used for direct generation, rather than providing a local download link.}
\label{tab:hosts}
\small
\begin{tabular}{@{}lrr@{}}
\toprule
Host & Mirrors & Models \\
\midrule
TensorFiles & 28{,}318 & 24{,}386 \\
Hugging Face & 21{,}379 & 8{,}979 \\
TensorArt* & 599 & 569 \\
CivitasBay & 289 & 266 \\
Shakker & 82 & 60 \\
TensorHub* & 79 & 77 \\
LoRADude & 19 & 19 \\
ModelScope & 2 & 2 \\
\midrule
Total & 50{,}767 & 29{,}331 \\
\bottomrule
\end{tabular}
\end{table}

Counting only mirrors that are live or not known to be removed, 28,747 (83.5\% of total studied deepfake models) have at least one mirror. For 205 of these, every mirror found is on a generation platform. The remaining 28,542 models (82.9\%) have at least one mirror with a download link.

\paragraph{Mirrors per model.} 
Table \ref{tab:mirrors-per-model} outlines the distribution of mirrors per each unique deepfake model assessed within this study. We find a mean of 1.47 mirrors per deepfake model within this study, or 1.73 mirrors per model with $\geq$1 mirror, and a median of 1 amongst mirrored models. The most mirrored entry is a collection of 83 different versions with 160 total mirrors. This is a collection targeting the creation of multiple individuals. The most mirrored model targeting a single individual has 102 mirrors across 7 versions. 

\begin{table}[h]
\caption{Distribution of mirrors per model. We find just one indexed mirror for most models within the study (including mirrors later removed), whilst a small number of models, generally targeting more famous, female, celebrities, have a large number of mirrors.}
\label{tab:mirrors-per-model}
\small
\begin{tabular}{lrr}
\toprule
Mirrors per model & Models & \% \\
\midrule
0 & 5{,}108 & 14.8 \\
1 & 21{,}030 & 61.1 \\
2 & 4{,}079 & 11.8 \\
3--5 & 3{,}268 & 9.5 \\
6--10 & 768 & 2.2 \\
11--99 & 184 & 0.5 \\
$\geq$100 & 2 & 0.0 \\
\midrule
Total & 34{,}439 & 100 \\
\bottomrule
\end{tabular}
\end{table}

\paragraph{Alternative-platform listings.} CivArchive also lists 11,733 deepfake models that can be found on what we define as "alternative-platform listings". Almost all of these are found on SeaArt (11,700) with smaller numbers on CivitasBay (263), TensorArt (58), Tungsten (20), LoRADude (11), TensorHub (8), Yodayo (4), Moescape (4), and PixAI (3). Unlike mirrors, these listings are not associated with a precise file-matched hash, so we cannot confirm that the platform holds exactly the same weights or file URL. We report them separately and do not count them as mirrors. Notably, TensorArt and TensorHub appear both here and among mirrors, as CivArchive records some hash matched copies on these platforms. 

\section{Model removal analysis}
We find that most of the deepfake models found tagged as a "Celeb" model and identified in  \cite{hawkins2025deepfakesdemandriseaccessible} still remain listed online. Table \ref{tab:popularity} analyses this by model popularity, judged by the number of downloads the model had at the time of the initial study by \cite{hawkins2025deepfakesdemandriseaccessible}. These results show that more popular deepfake models are, unsurprisingly, more likely to still be available on another platform. 

\begin{table}[h]
\caption{Availability across platforms by historic Civitai download quartile.}
\label{tab:popularity}
\small
\begin{tabular}{lrrrr}
\toprule
Quartile & Models & \% Verified downloadable & \% Downloadable and/or listed & Median downloads \\
\midrule
Q1 (least) & 8,610 & 4.0 & 45.2 & 67 \\
Q2 & 8,610 & 8.9 & 93.9 & 153 \\
Q3 & 8,609 & 19.7 & 96.9 & 297 \\
Q4 (most) & 8,610 & 42.1 & 98.0 & 735 \\
\bottomrule
\end{tabular}
\end{table}

\section{Verifying Hugging Face mirrors}
\label{app:probe}
For each of the 21,379 mirrors found on Hugging Face we sent a HEAD request and a request for the file's first eight bytes to its download URL. A mirror was marked as "live" only if the URL resolved, the hash matched precisely with CivArchive records, and the file size was consistent. No file contents were downloaded in this process. Table ~\ref{tab:probe} provides the findings from the mirrors found. 16,537 mirrors were classified as live, 4,687 had been removed, and 155 were reachable but could not be verified. 
 
\begin{table}[h]
\centering
\caption{Results of verifying Hugging Face mirrors. A repository or unique model can appear in more than one row, and therefore these columns do not sum to the total listed.}
\label{tab:probe}
\small
\begin{tabular}{@{}l rrr @{}}
\toprule
Outcome & Mirrors & Repositories & Models \\
\midrule
\emph{Live} (SHA-256 verified) & 16,537 & 2,232 & 6,429 \\
\addlinespace
\emph{Removed} & 4,687 & --- & --- \\
\quad Repository disabled by Hugging Face & 4,306 & 26 & 2,837 \\
\quad Repository not found, private or deleted & 370 & 48 & 336 \\
\quad File removed, repository still exists & 11 & 5 & 6 \\
\addlinespace
\emph{Reachable, not verified} & 155 & --- & --- \\
\quad Gated (access request required; not requested) & 100 & 20 & 77 \\
\quad Empty or trivial file & 48 & 45 & 2 \\
\quad Size or hash not reported & 7 & 2 & 7 \\
\midrule
Total & 21,379 & 2,373 & 8,979 \\
\bottomrule
\end{tabular}
\end{table}

\paragraph{Removals} 
CivArchive records 4,628 mirrors associated with our population of deepfake models as removed from Hugging Face. We confirmed that 4,611 (99.6\%) of these mirrors were removed. We additionally find 76 mirrors not recorded by CivArchive, giving a total of 4,687 verifiably removed mirrors. For the 17 mirrors that were recorded as removed but we found to be live it appeared that the same URL had been restored again. CivArchive records no deletions on any other hosts, which may suggest it does not re-check them, rather than implying that nothing has been removed. We mark the date of removals in this paper as the day on which CivArchive record a mirror as deleted, and 4,440 (95.9\%) were marked as reported on 4 August 2025, with 188 on other days. 

\section{Finding mirrors by name}
\label{app:search}

For each live mirror on Hugging Face, we compared the name of its model, as found on Civitai, with the name of the repository holding it and with the mirror file's name. We do this at the repository level because this is how Hugging Face's search feature finds models on the Model Hub. We cleaned names by removing bracketed text, versions labels, and model-type terms (e.g. "LoRA"). Of the 16,237 live mirrors where a model had a usable name (98.2\%), the full name appeared in the repository name for 1.5\%, and any word was found in 4.0\%. For 76\% the name appeared only in the file name, whilst the name could be found in neither file name nor repository name for 19.6\%. We additionally took a random sample of 579 (9\%) of the 6,429 models with a live Hugging Face mirror and queried Hugging Face's model search with each model's cleaned name, and recorded whether any repository holding a verified live mirror of the model appeared in the first 100 results. We found that 4.0\% of these models could be found via this approach.

\section{TensorFiles Review}
\label{app:tensorfiles}
We were unable to crawl TensorFiles links due to automatic crawling of files being prohibited by the platform's \textit{robots.txt} information. We obeyed this stipulation, and instead we randomly sampled 100 TensorFiles mirror links and manually inspected the link from CivArchive to determine if it appeared to still be live. By clicking the link from CivArchive, we were redirected to a TensorFiles page which referenced the specific hash of the model we inspected. For all models we found no evidence of the mirror being removed, though we did not directly attempt to access any file from the platform. 

\end{document}